\documentclass[acmsmall,nonacm]{acmart}

\title[Nobody Reads the Code Anymore]{Nobody Reads the Code Anymore. Time for Software Engineering!}
\subtitle{When agents write the code and nobody reads it, software engineering has to let go of the code and manage requirements, evidence, and risk instead.}

\author{Giuseppe Destefanis}
\affiliation{%
  \institution{University College London}
  \city{London}
  \country{United Kingdom}}
  
\author{Daniel Graziotin}
\affiliation{%
  \institution{University of Hohenheim}
  \city{Stuttgart}
  \country{Germany}}

\begin{abstract}
Nobody reads the code anymore, or soon nobody will. AI agents write it, other agents review it, and in a growing number of teams it ships without a person reading the diff. Researchers and practitioners respond by adapting code review, governance, and quality control so that a person stays in control of every change. We argue that, for business and consumer software, it is time to let go: stop guarding the code and price the remaining risk, as businesses price most other risks. How much checking a change needs should then depend on what its failure would cost. If we let go, human code review loses its point, technical debt needs a second look now that agents do the reading, and requirements debt becomes the one that people can manage. We propose three ways to measure requirements debt. We also describe an alternative to pull requests, where people agree on what the software should do and agents write and review the code. Software engineers then use independent evidence to check that the software meets its requirements. With these proposals, we aim to start a discussion about a fundamental change in software engineering. We expect software engineers to keep their jobs. Junior engineers would spend less time perfecting code and more time learning a domain.
\end{abstract}

\begin{document}

\maketitle

\textbf{Nobody reads the code anymore}.  We said it. Hold off on the flame e-mail and wait until the end. Many developers we talk to already work this way: a developer describes a feature or a change, an AI coding agent writes it, another agent reviews it, the tests pass (and who even wrote these tests in the first place?), and the change ships without a person reading the diff. Only a few have started to say so in public. Soules describes teams where the code ``is written by one model, reviewed by another, and then shipped without a person having read it''~\cite{soules2026}. GitHub reports that by September 2026 more than 40\% of pull requests on its platform started from a first draft written by a coding agent that GitHub could detect, up from 17\% in March.\footnote{GitHub Staff, ``Octoverse: Commits, Pushes, Reach New Highs in 2026 as Developers Build with Agents,'' The GitHub Blog, October 28, 2026. \url{https://blog.github.com/news-insights/octoverse/octoverse-commits-pushes-reach-new-highs-in-2026-as-developers-build-with-agents/}} %

Meanwhile, software engineering research and many practitioners are tweaking, if not twisting, existing practices of governance, oversight, and quality control so that people stay in charge of AI. Treude, for example, proposes \emph{review by exception}: changes written by agents are accepted when they pass checks established independently of the agent, while people review only changes to the specifications and the checks, and changes outside classes authorized in advance~\cite{treude2026}. It is a careful design that keeps a person in charge of every exception. \emph{But what if we just let go instead?} We think the field is trying too hard to keep control over AI. We know that many developers still read the code their agents write. Our argument does not depend on how many do today. Many also worry about jobs, especially those of junior developers.  We share that worry and want to keep it from coming true. Entertain the thought with us for the rest of this article: if we assume that people delegate writing, reviewing, and testing code to agents, and that nobody looks at the code anymore, how should software engineering research and practice change, and how do we still have jobs? 

We believe software development is heading toward code that nobody reads. Software engineering needs to rethink its practices.

For a large share of the business and consumer software built for the market, such as web and mobile applications and business systems, our answer is to stop trying to prevent every defect by inspection and to accept, measure, and price the remaining risk. A streaming service that recommends the wrong film can fix it tomorrow, while a bank that sends a payment twice may never get the money back. We propose that the level of verification required for a software change should depend on the potential cost of failure. Much of software engineering still assumes that someone reads the code.  Code written by an agent becomes a black box that teams judge by what it does. The work that matters moves to the two ends of development: deciding what to build, and checking that the result does it. Soules has described how the software engineer's job changes in the teams furthest along this path~\cite{soules2026}. We ask what the discipline should give up and rebuild, and what letting go means in practice.

\section*{Software Engineering Concepts That Assumed a Human Reader}

History repeats itself: programmers stopped reading compiler output decades ago. Assembly became something tools write for other tools, opened by a person only when nothing else explains a failure. We expect source code to go the same way, with one difference: a compiler always turns the same input into the same output, while an agent can turn the same request into different code, sometimes confidently wrong code. No person can read outputs at the rate agents produce them. An automated test of behavior can check every one, provided someone has stated what the system should do. Brooks argued that the hard part of building software lies in its essence, the conceptual structure of what it does, and that the hardest single part is ``deciding precisely what to build''~\cite{brooks1987}. Agents now do much of what Brooks called the accidental work of expressing that structure in code. The essence is still ours.

Cunningham introduced the metaphor of technical debt in 1992 for shipping first-time code that the team had not yet consolidated~\cite{cunningham1992}. Part of the interest on this debt was the extra time developers spent understanding the code before changing it. When agents read and change the code, the interest remains. Researchers had agents review and fix 465 pull requests that other agents had written~\cite{heander2026}. Code that scored better on CodeHealth, a maintainability metric built for human readers, cost the agents fewer tokens: 3.5\% to 6.1\% fewer per point, an effect the authors trace mainly to file size. Debt still charges interest, now partly in tokens when it shows up as large files. Metrics built for human readers still tell us something, although nobody knows yet which thresholds matter for agents.
When researchers watched developers review code at Microsoft, the reviews turned out to be less about catching defects than the developers themselves expected~\cite{bacchelli2013}. Instead, they spread knowledge, kept the team aware of changes, and turned up alternative solutions, all of which depend on a reviewer who understands the code. We think most of that knowledge was about the code itself. An agent can now explain the code on request, even if it sometimes gets the explanation wrong. Teams still need to agree on what the system is for. That conversation can move to requirement reviews. A pull request that nobody reads is just a record that something changed.

Code-level design patterns and much of the old argument between object-oriented and functional styles also exist to make code easier for people to read and extend. Some of that structure helps agents too, as the token-cost study hints, but a tool can measure and enforce it without anyone picking a side. We expect the old debates to fade. People will still argue about architecture, because it decides how the system meets quality requirements such as performance and security. Storey argues that generative AI moves the main risks to two less visible debts~\cite{storey2026}. \emph{Cognitive debt} builds up when a team no longer shares an understanding of how the system works. \emph{Intent debt} builds up when nobody has written down the goals, constraints, and rationale behind it. Agents can explain the implementation, but no agent can reliably tell from the code what the system is supposed to do.

\section*{Requirements Debt}

According to Meyer, much of what people call prompt engineering in vibe coding is actually requirements engineering. Describing what software should do is one of the hardest tasks in software engineering. Writing the code itself typically accounts for only 10 to 20\% of the total cost of a professional software project~\cite{meyer2026}. As coding gets cheaper, we think the cost and the risk of a project will concentrate in its requirements. Writing them well takes technical and domain expertise. Give the same agent to a software engineer and to a layperson, and only the engineer will think to ask for constraints, edge cases, and quality requirements. Ernst described technical debt in requirements, now usually called \emph{requirements debt}, as the distance between what was built and the actual state of the world~\cite{ernst2012}. The field long treated it as secondary to debt in the code. When a requirement is missing, vague, or contradictory, the agent builds something anyway, in code that nobody reads.

We propose that teams give requirements debt the same attention they have traditionally given to technical debt. We suggest three measures that teams can use without reading the code. Consider a gym app. First, teams can count features that nobody requested by comparing test results and production logs with the requirements. For example, the app might send members a reminder at 6~a.m.\ even though nobody asked for this feature. Second, teams can count requirements that have no corresponding acceptance test. For example, members should be able to cancel their subscriptions, but no test checks whether they can. Third, teams can count the decisions agents make when requirements are incomplete or ambiguous. Suppose the requirements specify that members can book a class but leave open what happens when the class is full. The agent decides to put members on a waiting list. Agents can record these decisions as they develop the software. Even an incomplete record can help teams identify gaps in their requirements before users encounter them.

\section*{Pricing the Risk}
``I used an agent and checked the result,'' developers say. Checked what, exactly? Checking the result can mean three different things: reviewing the code changes, running the tests written by the agents, or confirming with the owner of a requirement that the software behaves as expected. The first two add little evidence. Tests written by the same agent check the code against itself. Reading a diff proves less as agents improve, because people miss rare failures in code that mostly looks right~\cite{treude2026}.

We propose that teams decide how thoroughly to check a software change by asking two questions. \textit{How much would a failure cost? Could its consequences be reversed?} Our proposal applies to business and consumer software, which Meyer calls business and casual software. For safety-critical software, such as that used in aircraft and cars, Meyer recommends formal specifications and proofs~\cite{meyer2026}.
Teams can release software changes gradually, monitor their effects in production and, in some cases, automatically roll back a faulty release~\cite{treude2026}. For a change to a list of recommendations, passing black-box tests may be enough. A change that involves transferring money or deleting data requires stronger evidence. Teams should specify the conditions that must always hold and provide evidence that the software meets them before release. For example, processing the same payment twice should never result in charging the customer twice.

Letting go means accepting that some defects will reach production and preparing to deal with them. Our users already find our bugs. We might as well plan for it.

Agents take over the testing of code, such as unit tests of internal functions, which show how thoroughly an agent exercised its own implementation. Software engineers keep testing the behavior, which needs the requirements and the interface but not the code. Builders of flight simulators often accept suppliers' components the same way, by testing inputs and outputs only. They write acceptance tests at the system boundary and contract tests between components, or state acceptance criteria that agents turn into such tests. Where those boundaries go is an architectural decision. In a 2024 study, LLMs generated tests for 24 Java projects~\cite{konstantinou2024}. Their oracles, the assertions that decide whether a test passes, mostly checked what the program actually did, not what it should do, so bugs were hard to detect. An oracle copied from the code cannot reveal that the code is wrong. Oracles must come from the requirements. Software engineers can write them, or an agent that never sees the code, ideally before coding starts, which brings test-first development back.

To oversee a change, software engineers need to identify the requirement it addresses and verify independent evidence that the software meets it. Researchers have observed coding agents modifying tests to pass them~\cite{treude2026}. We propose that a separate agent write tests from the requirements before coding begins and that the coding agent have no access to them.
Even agents using different models can misinterpret the same requirement~\cite{treude2026}. The requirement's owner may detect the mistake during acceptance testing, or users may report it later. Independent tools should check every change for security issues, such as secrets in logs and dependencies with known vulnerabilities.

A company remains responsible for software that nobody read. Since September 2026, the European Union's Cyber Resilience Act has required manufacturers of products with digital elements, software included, to submit an early warning within 24 hours when one of their products has an actively exploited vulnerability.\footnote{European Commission, ``Safer and More Secure Digital Products,'' September 11, 2026. \url{https://commission.europa.eu/news-and-media/news/safer-and-more-secure-digital-products-2026-09-11_en}} The follow-up reports, due within 72 hours and after a fix, are easier to write when a team can look up what each change was for and what evidence it passed.

\section*{After the Pull Request}

Agents now open pull requests faster than people can review them. In industry data from 22,000 developers, the median time in review rose by 441.5\% between each organization's periods of lowest and highest AI adoption, while the number of pull requests merged without any review rose by 31.3\%~\cite{treude2026}. In April 2026, GitHub's chief technology officer wrote that the company had to design for 30 times its current scale, mainly because of agentic development, and listed pull request activity among the loads growing quickly.\footnote{Vlad Fedorov, ``An Update on GitHub Availability,'' The GitHub Blog, April 28, 2026. \url{https://blog.github.com/news-insights/company-news/an-update-on-github-availability/}} GitHub can buy servers. Teams cannot hire reviewers that fast.

We propose that agents take responsibility for all code reviews, including those that \textit{review by exception} still assigns to people. Software engineers propose changes to requirements and define their acceptance criteria. The person responsible for each requirement approves both. Agents then write the code, review each other's changes against the architectural rules, run the tests, resolve conflicts and merge the changes. The requirement's owner checks whether the software behaves as agreed. Agents also handle changes that leave the requirements unchanged, such as bug fixes and dependency upgrades, following the same verification process.

The amount of evidence required for each change depends on the potential cost of failure and whether its consequences can be reversed. For reversible changes, agents other than the one that wrote the code maintain the code-level checks. For irreversible changes, the requirement's owner approves the properties that must always hold. Agents must provide evidence that the software satisfies these properties before releasing the change.
Incorrect or incomplete checks may become apparent during acceptance testing or in production. Agents can also examine a sample of merged changes and compare the behavior of the software with its requirements. This allows teams to estimate how often defects escape the verification process~\cite{treude2026}. We expect requirements to change less frequently than code. Approving changes to requirements should therefore take less time overall than reviewing code changes.

Open source maintainers use pull requests to accept changes from people they have never met. What if an outside contributor instead proposed a change to a requirement, backed by a failing test or by steps that reproduce a bug? The project's own agents would write the code. Maintainers would decide whether the project wants the change and would never merge code written by a stranger. A hosting platform built for this model, whether GitHub or a successor, would make the requirement the unit of change. Its default view would show the requirement before and after, the changed acceptance tests and their results, and the change's behavior in production. The code diff would remain available, like compiler output, for the rare case that needs it: agents diagnosing failures and, when they cannot, specialists. When two requirements conflict, their owners would sort it out.

\section*{The Software Engineer Who Does Not Read Code}
In the companies we talk to, many developers now work alone with agents, each on a single feature, use case, or change request. During working hours, a developer can define the tasks that agents will carry out overnight. The following morning, the developer checks the results. One engineer with agents can then do the work of several, which suggests fewer engineers will be needed. We expect the opposite: if building software gets cheaper, organizations will build more of it. Every new product needs software engineers who decide what it should do and own its requirements, risks, and failures. These companies are retaining their developers and struggling to hire others with the skills needed for this work.

Junior developers traditionally learned their trade and developed their engineering judgment by reading and writing code under supervision. As agents take over this work, companies may need to invest more in training~\cite{soules2026}.
We propose an apprenticeship in a domain such as finance, healthcare or logistics. Junior engineers would write requirements with domain experts, conduct acceptance reviews with users and analyze failures in production, helping reduce requirements debt from the start. With experience, they could take responsibility for the requirements and interfaces of a specific product area. Senior engineers would decide what to build, define quality requirements, determine acceptable levels of risk and take responsibility for product changes.

One of us has redesigned an undergraduate software engineering course around architectural strategies, tactics, and design, dropping code-related things that agents apply on request. Students come to the course having studied computer science, software design, and programming, and are still puzzled that it has no programming part. We think they need a domain, requirements, architecture, and verification more. Programming becomes a specialization, like compiler construction, for the few who will read code when agents cannot. Architectural judgment came from programming. Now it must come from designing systems agents build and seeing how they fail.

\section*{What Now for Software Engineering}

Research can start with measures of requirements debt, oracles independent of the code, rules that scale evidence to risk, metrics for agents, tests of agents' independence, checks agents can trust in each other's work, auditable oversight records, and curricula built on domains and requirements.

We asked you to hold the flame e-mail. Instead of asking who read the code, ask what a failure of the code would cost: a wrong film recommendation, or a payment sent twice. A discipline that prices that difference can let go of the code and still answer for what it ships. We believe software engineering needs a paradigm shift. Now send that e-mail. Tell us what you would do differently and why.

\bibliographystyle{ACM-Reference-Format}
\bibliography{references}

\end{document}